# Advancements in Microwave Bone Imaging: Tomographic Reconstruction of an Anthropomorphic Calcaneus Phantom Using a Specialized Imaging Prototype for Bone Health Applications

**Alessia Cannatà[1], Student Member, IEEE, Adnan Elahi[2,3], Member, IEEE, Martin O’Halloran[2,3,4], Marco Pasian[1], Senior Member, IEEE, Simona Di Meo[1], Member, IEEE, Giulia Matrone[1], Member, IEEE, and Bilal Amin[2,3,4]**

[1]Department of Electrical, Computer and Biomedical Engineering, University of Pavia, Pavia, Italy
[2]Translational Medical Device Lab, University of Galway, Galway, Ireland
[3]Electrical and Electronic Engineering, University of Galway, Galway, Ireland
[4]School of Medicine, University of Galway, Galway, Ireland

Corresponding author: Alessia Cannatà (alessia.cannata01@universitadipavia.it).

This work has been supported by the Erasmus+ Traineeship Programme.

**ABSTRACT** The evaluation and characterization of microwave imaging (MWI) prototype along with the optimization of imaging algorithm is a precursor step before the clinical study to measure *in vivo* dielectric properties. This study presents the microwave tomographic (MWT) image reconstruction of anthropomorphic calcaneus phantoms by using a specialized microwave bone imaging prototype. To this end, the 2D tomographic images of 3D experimental multi-layered (including skin, fat, cortical and trabecular bone) calcaneus-shaped phantoms were reconstructed. Liquid tissue-mimicking mixtures (TMM) for skin, fat, normal bone, osteoporotic bone, and osteoarthritic bone were prepared. The TMMs were dielectrically characterized over the frequency range of 1 - 4 GHz. The TMMs were poured into a calcaneus-shaped phantom that was placed in the imaging prototype. The imaging prototype was equipped with nine microstrip antennas, connected to a 2-port VNA through a 24-port switching matrix. The tomographic reconstructions were achieved around 3 GHz by using a Distorted Born Iterative Method (DBIM) with an Iterative Method with Adaptive Thresholding for Compressed Sensing (IMATCS). Qualitative and quantitative findings indicate that the employed method is suitable for reconstructing and distinguishing the properties of the mimicked human bone tissues. Indeed, the osteoporotic and osteoarthritic bone phantoms can be differentiated with an average percentage difference of 25%. The target region (i.e., trabecular tissue) is correctly located and its diseased condition can be determined from its retrieved properties for all the phantoms, showing a Structural Similarity Index of at least 82%. This work proves the potential clinical utility of MWI in bone health assessment.

## I. INTRODUCTION

Musculoskeletal conditions, such as temporary issues like strain or sprain or even chronic problems like osteoporosis and osteoarthritis, significantly impact the quality of life of about 1.71 billion people worldwide, including more than 150 diseases which limit mobility, cause pain and lead to disability in 160 countries [1]. Joints, bones, and muscles are the most sensitive anatomical regions to the aforementioned musculoskeletal diseases. Currently, the most commonly used clinical technique to assess bone and joint health is Dual-Energy X-ray absorptiometry (DXA), which allows for direct quantitative measurement of bone mineral density (BMD) [2]. Nonetheless, it presents limitations firstly due to the employment of ionizing radiation, which may cause long-term effects on the tissues, as well as low portability of equipment and testing costs [2]-[3]. Moreover, it does not retrieve any characteristic related to the quality and the composition of the investigated bone tissues, since via DXA it is not possible to distinguish between the contribution of bone inner tissues and the surrounding soft ones which may affect the measurement [3]. On the other hand, Quantitative Computed Tomography (QCT), which can provide good-resolution images of the regions of interest and is less subjected to soft-tissue-related errors, is less used in the clinical routine because it employs high-intensity X-ray doses, involving even very expensive equipment [3].

Microwave Imaging (MWI), instead, can address these limitations by producing images based on the dielectric contrast between the investigated biological tissues [4]-[7]. Indeed, it has emerged as a promising diagnostic imaging technique for different clinical applications, being already explored in breast cancer detection [4], [8]-[13], brain stroke diagnosis [14]-[16] and cardiac imaging [17]. Beyond the use of non-ionizing radiation, the employment of MWI technologies determines other significant advantages including portability (since the systems are often more compact and portable compared to MRI or QCT machines) and cost-effectiveness (the required equipment is generally less expensive compared to other scanners, making it a more accessible option for healthcare facilities). From a quantitative point of view, it can achieve sufficient spatial resolution and penetration depth for the aforementioned specific applications, making it provide reliable diagnoses based on the detected dielectric properties.

Studies have found that the degree of bone mineralization is related to variations within their dielectric properties [18]. Thus, monitoring such bone properties is fundamental to reveal the presence of diseases like osteoporosis and osteoarthritis [2]-[3], [18]-[20].

To date, very few studies have reported the *in-vivo* dielectric properties of human bones. Moreover, the existing works in the literature focused on the characterization of the properties of the bone tissues, are limited to a small frequency range of up to nearly 1 GHz [2], [21]. Additionally, previous studies have assumed bone as a homogenous tissue, while actually, bone is a composition of cortical and trabecular bone having different dielectric properties, including other surrounding subtle layers with specific properties. However, the reported data suggest promising results in reconstructing bone dielectric properties and establishing their relationship with bone health. Particularly, in [2], the authors demonstrated a correlation between BMD and MWT images. Nonetheless, these studies have been conducted on small groups of patients and no established MWI device has been proposed in the clinical practice yet to investigate the *in-vivo* dielectric properties of human bones within microwave frequencies

Since *in-vivo* studies are rare, and this kind of investigation requires patients and specific resources, many studies so far have been conducted on experimental phantoms involving the use of tissue-mimicking materials (TMMs) [16], [22]-[26]. This can help in testing and improving the diagnostic potential of novel technologies based on MWI. Thus, even though multiple works have focused on MWI imaging for bone health assessment, they have considered a simplistic representation of phantoms, mostly modelling the bone as cylindrical structures [27]-[29]. These studies, overall, have investigated applications related to the detection of bone lesions, even by introducing artificial intelligence approaches.

In this study, six different experimental calcaneus-shaped multi-layer phantoms have been realized, which were composed of liquid and solid TMMs. The peripheral location of the calcaneus makes it suitable for MWI applications, in a perspective to do such investigation on real patients. The proposed liquid TMMs (based on deionized water, salt and Triton-X 100) were firstly dielectrically characterized over the frequency range of 1 - 4 GHz, to assess whether they could reproduce the dielectric properties of the reference human bone tissues (i.e., skin, cortical bone, healthy and diseased trabecular bone). One of the main advantages of using these mixtures is that their electromagnetic parameters can be predicted based on the concentrations of the ingredients. This is achieved using a binary fluid mixture model, such as Böttcher's formula, [23], [30], which leverages the Debye models applicable to both Triton-X 100 and saline water. Subsequently, the phantoms underwent imaging tests to validate the capability of the proposed imaging method in reconstructing each experimental scenario. The trabecular bone region is the main target to detect since it is the most sensitive tissue to musculoskeletal conditions.

The physical location and the structure of the human calcaneus within the body make it feasible to resolve complex interfaces at the aforementioned frequencies. Even though the composition and properties of the involved tissues may complicate the scenario, this may increase the diagnostic potential of such technologies by highlighting an appreciable dielectric contrast between the trabecular bone (i.e., the region to be detected) and the other tissues of interest. As an example, in [31] an average percentage difference between the relative permittivity of the skin and trabecular bone of 70% is reported, while the average percentage difference between the relative permittivity of trabecular bone and cortical bone is 48%, in the frequency range of 0.5 – 5 GHz

Measurements on the different phantoms have been performed to retrieve and evaluate both qualitatively and quantitatively their properties. A preliminary analysis of the simplest phantom of the present work has been conducted previously in [26], revealing promising results. The proposed imaging method has already been employed in previous works [22]-[23], [26]-[28] involving simpler phantoms. The reconstructed 2D images have been achieved through a MWT approach within the 1-4 GHz frequency range. This specific frequency range has been chosen according to previous works relating to the properties’ reconstruction of experimental breast and bone phantoms in the context of microwave imaging assessment [9], [22]. Moreover, as reported in [31], reconstruction frequencies of about 3 GHz are preferable in such MWI applications to discriminate among the different tissues of the human calcaneus. This also allows to reach a proper penetration depth (nearly 5 cm) which suits the purposes of the proposed application for the human region of interest. Moreover, the antennas involved in the present study were designed to resonate at 3 GHz [9].

A combination of two tomographic imaging algorithms has been used to obtain the reconstructions of the proposed phantoms: the Distorted Born Iterative Method (DBIM) and an Iterative Method with Adaptive Thresholding for Compressed Sensing (IMATCS), to properly retrieve the position and the properties (i.e., the relative permittivity ($\varepsilon_r$) and conductivity ($\sigma$ (S/m))) of the involved TMMs [33]-[36].

This work introduces two main novelties. Firstly, multi-layer phantoms have been tested even considering the presence of the skin layer, for the first time made by using either liquid or solid TMMs. This layer is often neglected in works involving experimental phantoms, due to its challenging realization (skin is 2 mm thick at most in realistic scenarios [37]) and because its higher dielectric properties, compared to the other bone tissues, may cause distortions and strong reflections [37]-[40]. Moreover, conformal phantoms have been employed, with the same shape and dimensions as the human calcaneus, since the proposed method previously revealed good results in reconstructing the same scenario both in a numerical [32]-[34] and an experimental environment [22], [26] involving simpler phantoms. Despite the human calcaneus typically consists of various tissues with different densities such as skin, muscle, fat, cortical bone, and trabecular bone—each creating interfaces that complicate the study of interactions between biological materials and EM signals—the proposed DBIM-IMATCS approach effectively demonstrated to overcome these challenges by delivering reliable images even in a configuration including multi-layered structures with varying dielectric properties.

Particularly, two different 3D models have been developed to mimic the human calcaneus - i.e., a 3D printed polylactic acid (PLA) mold and a carbon black anatomically realistic structure - and the performance in the reconstruction of their properties was retrieved and compared. Previous studies have found that the presence of 3D PLA layers may affect the measurements and cause strong electromagnetic (EM) reflections [23]. For this reason, a carbon black-based calcaneus phantom has been considered as well to realize a multi-layered experimental phantom. The cavities of the proposed model were meant to be filled by liquid materials, avoiding perturbance to the signals due to the presence of PLA structures and aiming at removing any unwanted artifact from the final images.

The remainder of the paper is organized as follows: Section II presents the development and characterization of the liquid TMMs, describes the imaging prototype, the DBIM/$L_2$-IMATCS tomographic imaging algorithm and the performance metrics used to evaluate the achieved results. Section III describes the achieved dielectric properties and discusses the qualitative and quantitative performance of the obtained reconstructions. Some considerations on the robustness of the proposed method are presented as well. Finally, conclusions are provided in Section IV.

## II. METHODS

### *A. REALIZATION OF THE TMMs*

Five liquid TMMs have been developed to mimic the dielectric properties of different human bone tissues (including cortical bone (CB), healthy, osteoporotic, and osteoarthritic trabecular bone (TB), and skin tissue). The recipes to obtain these materials involved the use of three ingredients: deionized water, Triton-X 100 and salt (NaCl), as shown in Table I. A solution of deionized water and salt is prepared at first. The right amount of Triton-X 100, according to the recipe, is then slowly poured into the same glass beaker. The whole solution is mixed until the disappearance of the air bubbles, for 3-4 minutes. The main advantages in dealing with this kind of liquid TMMs are that they are easy to produce, reusable, long-term stable, and suitable for both characterization and imaging purposes [23]. Once the mixtures were prepared, they were poured into plastic labelled containers and stored at 22°C.

One main drawback of Triton-X 100-based liquid phantoms is that when the quantity of Triton-X 100 reaches 40-50% within the mixture of deionized water and salt, the liquid TMM becomes very viscous and almost solid [24]. To avoid this issue, all the measurements involving osteoarthritic trabecular bone and skin TMMs were conducted shortly after developing the phantoms (1-2 hours).

### *B. DEVELOPMENT OF 3D EXPERIMENTAL MODELS*

Two different 3D multi-layered models have been considered to represent the realistic human calcaneus with its actual dimension. The former is a 3D-printed PLA mold (mold A), and the latter is a carbon black mold (mold B). For what concerns the mold A, the skin TMM is meant to be poured in the outermost layer, followed by the cortical and the trabecular bone TMMs. However, phantoms without unnecessary plastic interfaces are needed to mimic more realistic scenarios, therefore we employed a phantom we refer to as “mold B”. Therefore, beyond its support function as a mold it is even an

TABLE I
LIQUID TMMS RECIPES

| Mimicked tissue | Ingredients | | |
| --- | --- | --- | --- |
| | **Triton -X 100 (ml)** | **Deionized water (ml)** | **NaCl (g/l)** |
| CB | 77 | 23 | 0.8 |
| Healthy TB | 62 | 38 | 0.8 |
| Osteoporotic TB | 68 | 32 | 0.8 |
| Osteoarthritic TB | 50 | 50 | 2.4 |
| Skin | 40 | 60 | 5.2 |

CB = cortical bone, TB = trabecular bone.

actual phantom. Particularly, it is represented by a carbon black-based 3D structure, composed of carbon black, graphite, polyurethane and isopropanol. Detailed directions on the preparation of such materials are provided in [23]. In mold B, the layers themselves are carbon black solid TMMs, representing the dielectric properties of the skin and the cortical bone [23]. This second model, thus, allows for the realization of a complete phantom composed of four layers, including even the fat layer (between the skin and the cortical bone regions). This last one has been realized by using a 100% Triton-X liquid, as already developed in [40]. In [40], the authors developed different mixtures based on the same ingredients (i.e., Triton-X 100, deionized water and sodium chloride) to mimic the dielectric properties of the human bone tissues, finding a good alignment with the reference data. Particularly, the fat-like mixture, which has been dielectrically characterized in the frequency range of 0.5-4 GHz over three days to assess the stability of its properties ($\varepsilon' = 8$, $\sigma = 0.25$ S/m at 3 GHz), showed a 6% percentage difference against the reference human tissue, proving the suitability of the mixture to represent the human fat properties.

Figure 1 shows both the described molds used in this experimental study. In this work, both a healthy and a diseased scenario have been investigated and a total of six phantoms have been realized by combining the different molds and the mixtures representing the trabecular bone (i.e., P1: mold A, healthy scenario; P2: mold A, osteoporotic scenario; P3: mold A, osteoarthritic scenario; P4: mold B, healthy scenario; P5: mold B, osteoporotic scenario; P6: mold B, osteoarthritic scenario) (Table II).

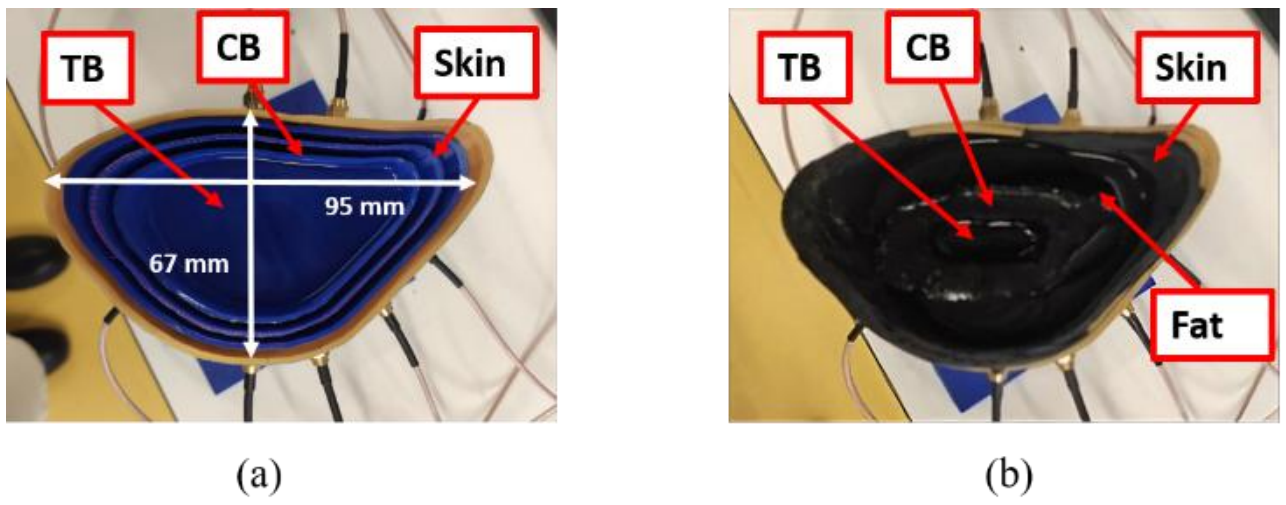

**FIGURE 1. Physical representations of the two molds: PLA-based three-layer mold (mold A) (a); carbon black four-layer mold (mold B) (b). In Figure 1 (a) the white arrows represent the dimension of the PLA support of the two molds.**

TABLE II
ANTHROPOMORPHIC PHANTOMS COMPOSITION

| Phantom name | Characteristics | |
| --- | --- | --- |
| | **Trabecular bone** | **Mold type (see Fig. 1)** |
| P1 | Healthy | A |
| P2 | Osteoporotic | A |
| P3 | Osteoarthritic | A |
| P4 | Healthy | B |
| P5 | Osteoporotic | B |
| P6 | Osteoarthritic | B |

### *C. DIELECTRIC CHARACTERIZATION SETUP AND PROCEDURE*

The liquid TMMs were arranged in plastic containers and underwent dielectric characterization in a frequency range between 1 and 4 GHz. The measurements have been performed through an open-ended coaxial slim probe (i.e., Keysight slim form probe 85070E) and a Keysight E5063A Vector Network Analyzer (VNA). A mechanical mover has been employed to correctly position the probe within the liquid TMMs, as shown in Figure 2. The real part of the complex dielectric permittivity ($\varepsilon'$) and the conductivity ($\sigma$ (S/m)) were computed by collecting five measurements for each TMM to get more reliable results. The experimental setup has been calibrated through the use of three known loads (i.e., air, deionized water, and short circuit) and the measurements have been carried out at 22° C. The Intermediate Frequency (IF) of the VNA has been set equal to 1 kHz as a trade-off between the accuracy of the collected measurements and the time required for the single measurement. The dielectric properties of a saline solution at 0.1 M were measured as well to verify the calibration [22], [41]. In particular, the uncertainty (in percentage) $ACC_{UC}$ of the accuracy has been calculated as:

$$ACC_{UC} = \frac{(y_{meas}(f) - y_{ref}(f))}{y_{ref}(f)} \times 100 \tag{1}$$

where $y_{meas}$ represents the measured dielectric properties of the 0.1 M saline solution, while $y_{ref}$ is the corresponding reference dielectric properties from [42]; $f$ indicates the frequency vector. Moreover, the uncertainty $REP_{UC}$ related to the repeatability of the performed measurements has been calculate as follows:

$$REP_{UC} = \frac{(y_{meas}(f) - y_{mean}(f))}{y_{mean}(f)} \times 100 \tag{2}$$

where $y_{mean}$ represents the mean of 9 measurements performed on the 0.1 M saline solution. Both the metrics have been calculated separately in terms of $\varepsilon'$ (i.e., real part of the relative permittivity) and $\sigma$ (S/m) (i.e., conductivity) respectively. The values achieved from this analysis are tabulated in Table III, where the total combined uncertainty (defined as the sum of the two metrics) is reported as well.

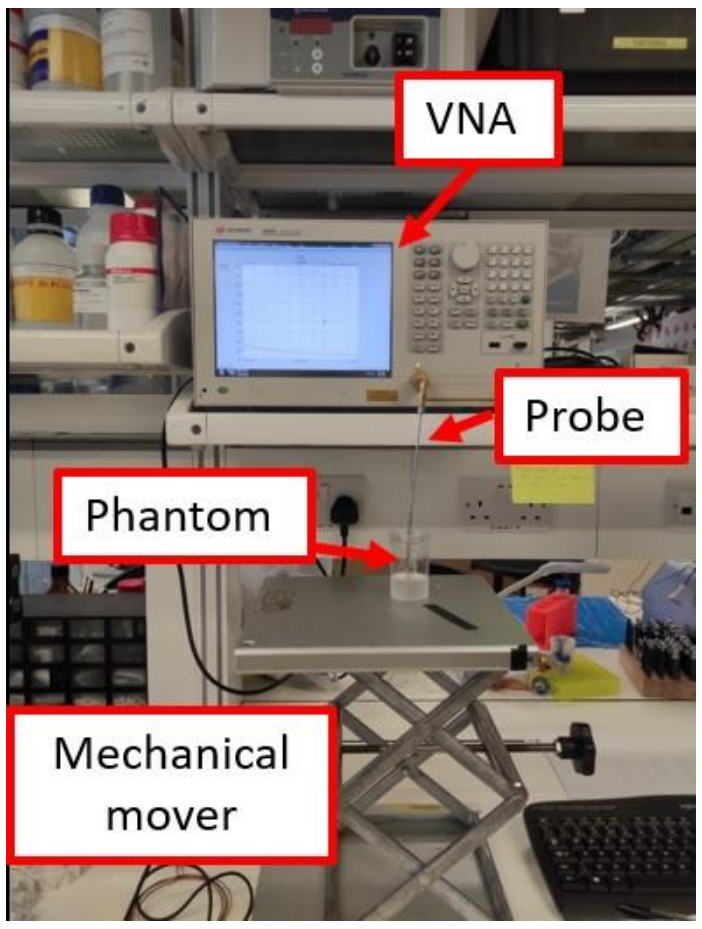

**FIGURE 2. Dielectric characterization setup.**

TABLE III
PERCENT UNCERTAINTY OF ACCURACY AND REPEATABILITY OF MEASUREMENTS

| Parameter | $\boldsymbol{\varepsilon}'$ | $\boldsymbol{\sigma}$ (S/m) |
| --- | --- | --- |
| *Uncertainty of the accuracy* $ACC_{UC}$ (%) | 0.05 | 1.36 |
| *Uncertainty of the repeatability* $REP_{UC}$ (%) | 0.04 | 0.1 |
| Combined (%) | 0.09 | 1.46 |

## *D. IMAGING SETUP*

The proposed imaging prototype is depicted in Figure 3. The measured signals were collected through nine microstrip antennas which were arranged in a planar configuration and equally spaced around a specific 3D-printed PLA support container where the mold A and B were housed. The antennas have been connected through flexible cables to a ZN-Z84 24-port switching matrix followed by a 2-port ZNB40 VNA (Rohde and Schwartz GmbH, Munich, Germany). These microstrip antennas were previously employed for microwave breast and bone imaging applications. As an example, they have been used in a system involving a 16-element antenna array on patients in the field of breast imaging applications [9], [43], [44]. For this reason, even in the present work no matching medium has been employed for the proposed investigations.

The measurements have been carried out in the frequency range of 1 - 4 GHz over 200 linearly spaced points and a single record for each transmit-receive antenna pair has been considered for the 2D tomographic reconstructions, for a total of 36 signals (i.e., $N(N-1)/2$ where $N$ stands for the number of antennas). The VNA input power has been set to -10 dBm. Since the ZNB40 VNA used in our measurements has a dynamic range of 90 dB, this input level is high enough to produce a strong signal above the noise floor, yet low enough to prevent saturation of the VNA's receivers or any non-linear effects in the material under test.

Data have been acquired with and without the liquid TMMs in place. The measurements related to only empty mold A and B have been used to calibrate the data.

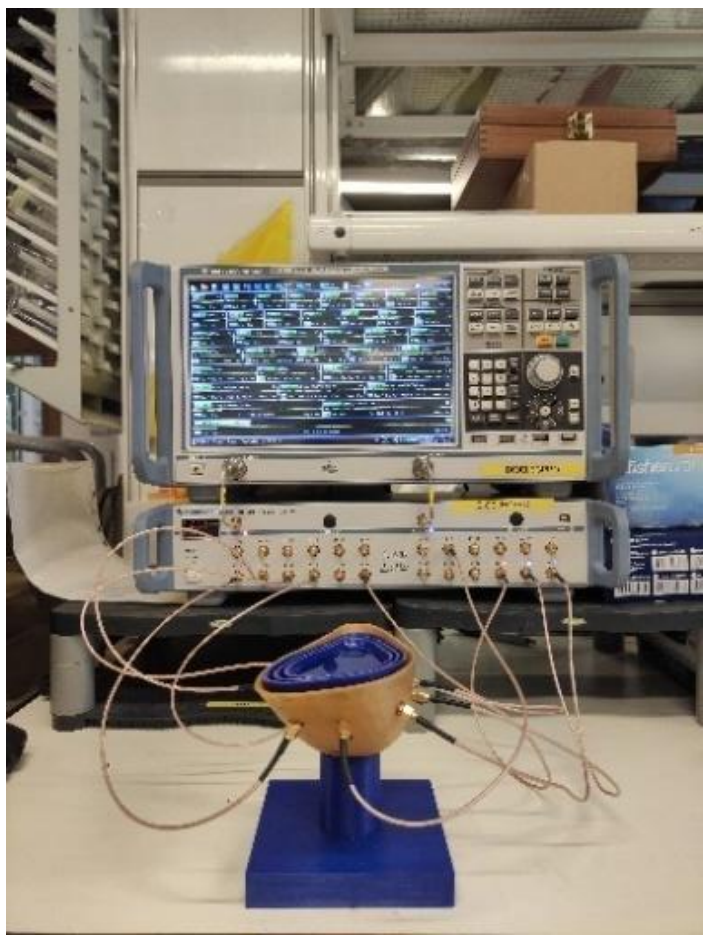

**FIGURE 3. Imaging setup with the mold A in place.**

## *E. IMAGE RECONSTRUCTION USING DBIM FORMULATION AND IMATCS ALGORITHM*

The main issue when dealing with tomography is represented by the intrinsic ill-posedness and non-linearity of the EM problem [34]. The former is due to the number of measurements which is smaller than the number of unknowns. The latter is related to the EM interactions within the heterogeneous target to be imaged [40]. For these reasons, non-linear methods are required to estimate the complex dielectric permittivity starting from the scattered EM field.

To reconstruct the unknown dielectric properties, a DBIM was employed, which was introduced first by [46]. This approximation linearizes the EM scattering wave by replacing the total field (i.e., $E_{tot}$) with a known incident field (i.e., $E_i$), in turn, estimated in the presence of a known background. The EM scattered field (i.e., $E_s$) at a certain measurement point ($r$) and angular frequency ($\omega$) can be described as:

$$E_s(r,\omega) = E_{tot}(r,\omega) - E_i(r,\omega) \tag{3}$$

$$= \omega^2 \mu \int_V G(r,r',\omega) * C(r',\omega) * E_{tot}(r',\omega) dr' \tag{4}$$

where $V$ stands for the volume, $G$ is the dyadic Green’s function and $C$ represents the unknown contrast function [34]. The IMATCS approach has been implemented at each DBIM iteration to find the *inverse solution* of the EM problem. A matrix transformation is required to manipulate data to correctly recover the signals and, thus, make the complex permittivity vector sparse [47]. Particularly, this approach is based on adaptive thresholding, where the initial threshold is exponentially decreased at each iteration. The IMATCS algorithm solves the unknown contrast function (i.e., $x$) starting from a set of measurements (i.e., $A$), as displayed below:

$$y = Ax \tag{5}$$

where $y$ represents the residual data vector. This process may lead to instability and divergence since the whole method is based on a linear approximation of non-linear measurements. To address this limitation, an $L_2$-regularization approach has been employed during each iteration of the IMATCS [22, 34, 47], which can be displayed as:

$$\min_x ||y - Ax||_2^2 + \xi_1 ||x||_0 + \xi_2 ||x||_2^2 \tag{6}$$

where the solution of the $L_2$-IMACTS can be given as:

$$x_{k+1} = (1 + \xi_2)^{-1} T_0 e^{-ti} (x_k + \xi_1 A^* (y - Ax_k))) \tag{7}$$

where $x_k$ is the unknown vector, $T_0$ is the initial threshold value, $t$ is the threshold step size, $A^*$ is the conjugate transpose of $A$ (i.e., the measurement matrix), $k$ is the iteration number and $\xi$ are the relaxation parameters which control the convergence.

### *F. FDTD MODELING AND CALIBRATION OF THE MEASURED DATA*

As previously outlined (Section II.D), 36 EM scattered signals from the nine microstrip antennas were collected. The experimental imaging scenario has been reproduced as a 2D imaging model to perform the numerical simulations. To do this in a two-dimensional numerical representation of the anthropomorphic phantom, the antennas were modelled as point sources. A finite-difference-time-domain (FDTD) method has been adopted to carry out the simulations. A homogeneous loss-less and non-dispersive background medium has been considered as the initial guess for the DBIM method (with Debye’s parameters $\varepsilon_\infty = 2.848$, $\Delta\varepsilon = 1.104$, $\sigma_s = 0.005$ S/m). The relaxation time constant was set equal to the constant value of 0.05 ps in such a way to simplify the FDTD simulations and no a-priori information has been considered to perform the inversion method. The comparison between the measured data and the simulated EM scattered ones provides the solution to the inverse problem [48]-[49]. Since the antennas employed in the FDTD 2D numerical model are not realistic, this may lead to propagation and scattering errors. As already done in previous works, a calibration procedure was applied before inversion, which followed different step [22], [50]. Firstly, two measurements were carried out in order to obtain the incident field of the considered system (i.e., the field without the phantom in place ($S_{obj}^m(f)$) and the total field (i.e., the field with the phantom in place within the 3D model ($S_{ref}^m(f)$). Secondly, a 2D FDTD simulation (i.e., $E_{ref}^s(f)$) has been performed to evaluate the incident field at receiver locations via a Matlab FDTD code, which simulates the reference data. Hence, the calibration of the signals was carried out before the inversion process, as displayed below:

$$E_{cal}^m(f) = \frac{S_{obj}^m(f)}{S_{ref}^m(f)} * E_{ref}^s(f) \tag{8}$$

### *G. EVALUATION OF THE RECONSTRUCTED TOMOGRAPHIC IMAGES*

The performance of the imaging algorithm in reconstructing the proposed experimental scenarios was quantitatively evaluated. In this work, two metrics have been calculated for this purpose: the Normalized Root Mean Square Error (NRMSE) and the Structural Similarity Index (SSIM). The former mathematically compares the reference and the reconstructed images computing the error pixel by pixel in a specific region, and it is defined as:

$$NRMSE = \|\varepsilon_r(f) - \varepsilon_r^*(f)\|_{L^2}^2 / \|\varepsilon_r(f))\|_{L^2}^2 \tag{9}$$

where $\varepsilon_r(f)$ is the complex dielectric permittivity of reference bone properties, while $\varepsilon_r^*(f)$ is the one of the reconstructed bone properties [16], [50]-[52].

The latter, instead, aims to compute the correlation between the two images based on parameters like luminance and contrast [22], [53]. The SSIM has been estimated by considering and comparing only the target region between the reference and the reconstructed image. Overall, these two metrics have been calculated in terms of the real and imaginary parts of the complex dielectric permittivity of the reference and reconstructed properties of the phantoms.

## III. RESULTS AND DISCUSSION

### *A. DIELECTRIC PROPERTIES OF THE TMMs*

The dielectric properties of the five proposed liquid TMMs (i.e., cortical bone (CB), normal trabecular bone (TB), osteoporotic trabecular bone (OP TB), osteoarthritic trabecular bone (OA TB) and skin TMM) have been characterized over the frequency range of 1 - 4 GHz. The results of the measurements are shown in Figure 4, where a comparison with the corresponding reference human tissues dielectric properties is provided as well [18], [42]. The dielectric properties of the TMMs demonstrated to be overall compliant with the dielectric properties of the corresponding human tissues. Indeed, the average difference between the real part of the complex permittivity of each pair of experimental-reference curves is less than ±10% for every liquid TMM. This represents a reasonably acceptable value when mimicking biological materials [23], which may differ a lot even among individuals. The strongest difference between the reference and reconstructed dielectric properties values has been observed for the osteoarthritic TMM, especially in terms of conductivity (i.e., green curve). Table IV shows the average values of the dielectric properties of these materials and the corresponding human tissues at 3 GHz.

The results of the dielectric characterization of the solid carbon black TMMs (i.e., the skin and cortical bone solid TMM involved in this study) have been reported previously in [23]. The characterization of such materials followed the same procedure described in Section II.C. Measurements were obtained from different positions to assess the homogeneity of the layer and get reliable results.

In Figure 5 the dielectric properties of the solid TMMs (i.e., the skin, cortical bone and normal trabecular bone TMM) from [23] are reported. A comparison against the properties of the corresponding human tissues is provided as well, from [18], [42]. A small mismatch can be noticed between the trends of the reference-reconstructed curves referred to as the conductivity of the skin. Nonetheless, as can be noticed from Figures 4 and 5, good results have been achieved and the mixtures were found suitable to represent the target human tissue in the investigated frequency range.

Moreover, in [23] the authors reported the average percentage difference between relative permittivity and conductivity values of reference tissues from Gabriel et al. [42] and the relative permittivity and conductivity values of proposed TMMs over 0.5–8.5 GHz. These values are summarized in Table V.

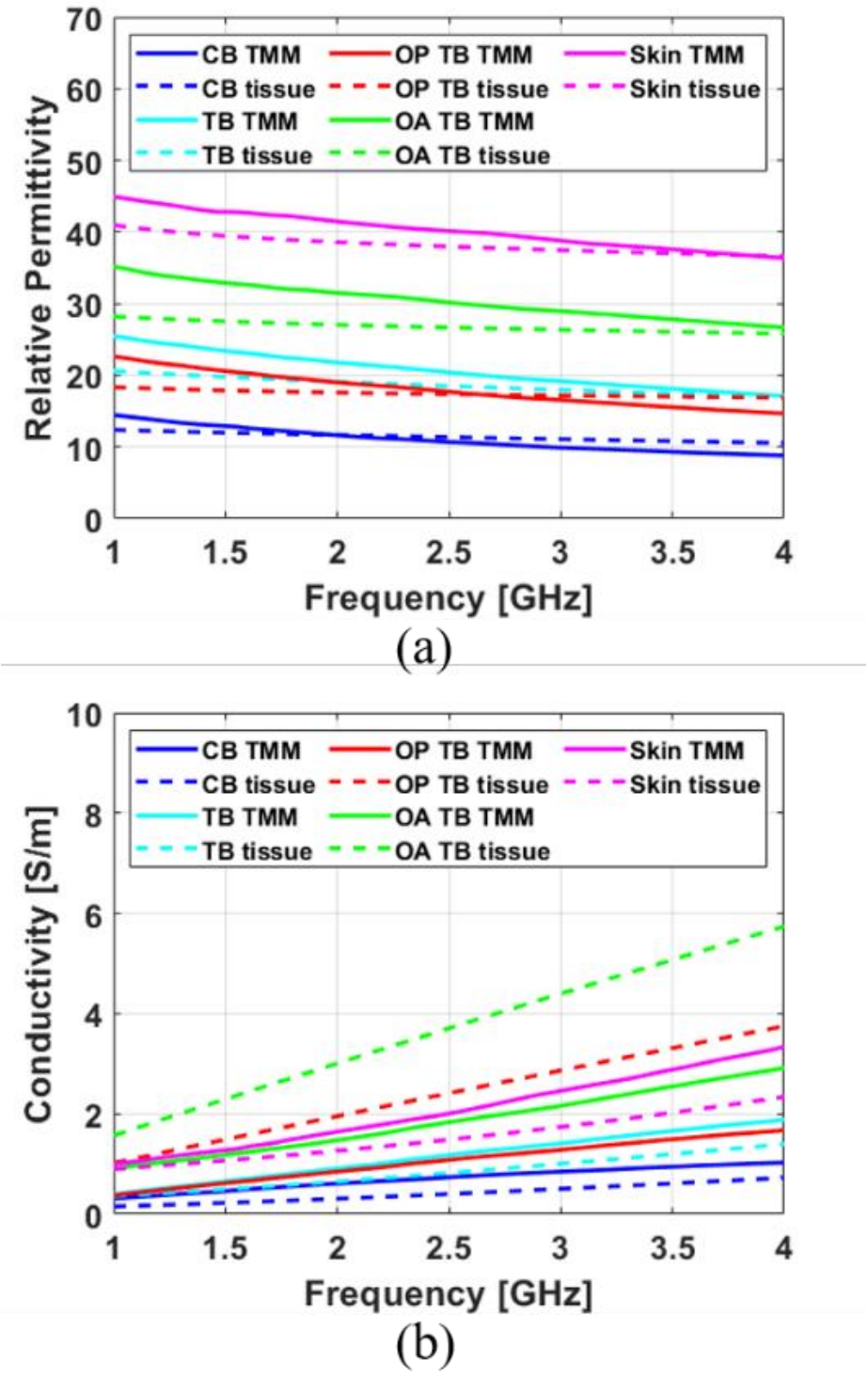

**FIGURE 4. Dielectric properties of the liquid TMMs (solid lines) and the corresponding biological tissues (dashed lines): (a) Relative permittivity and (b) Conductivity. (CB = cortical bone, TB = trabecular bone, OP = osteoporotic, OA = osteoarthritic.)**

## *B. 2D IMAGE RECONSTRUCTIONS OF MOLD A (PLA) EXPERIMENTAL PHANTOMS*

The liquid TMMs of skin, cortical bone and trabecular bone were poured within the corresponding tissue layers of the PLA 3D models. For the imaging acquisition, priority was given to the mold A measurements (i.e., phantoms P1, P2, P3), since it involved the presence of the skin liquid TMM which was the most challenging to handle because of its viscosity. Data were acquired through the nine microstrip antennas and the DBIM/$L_2$-IMATCS algorithm was applied to the 36 recorded signals.

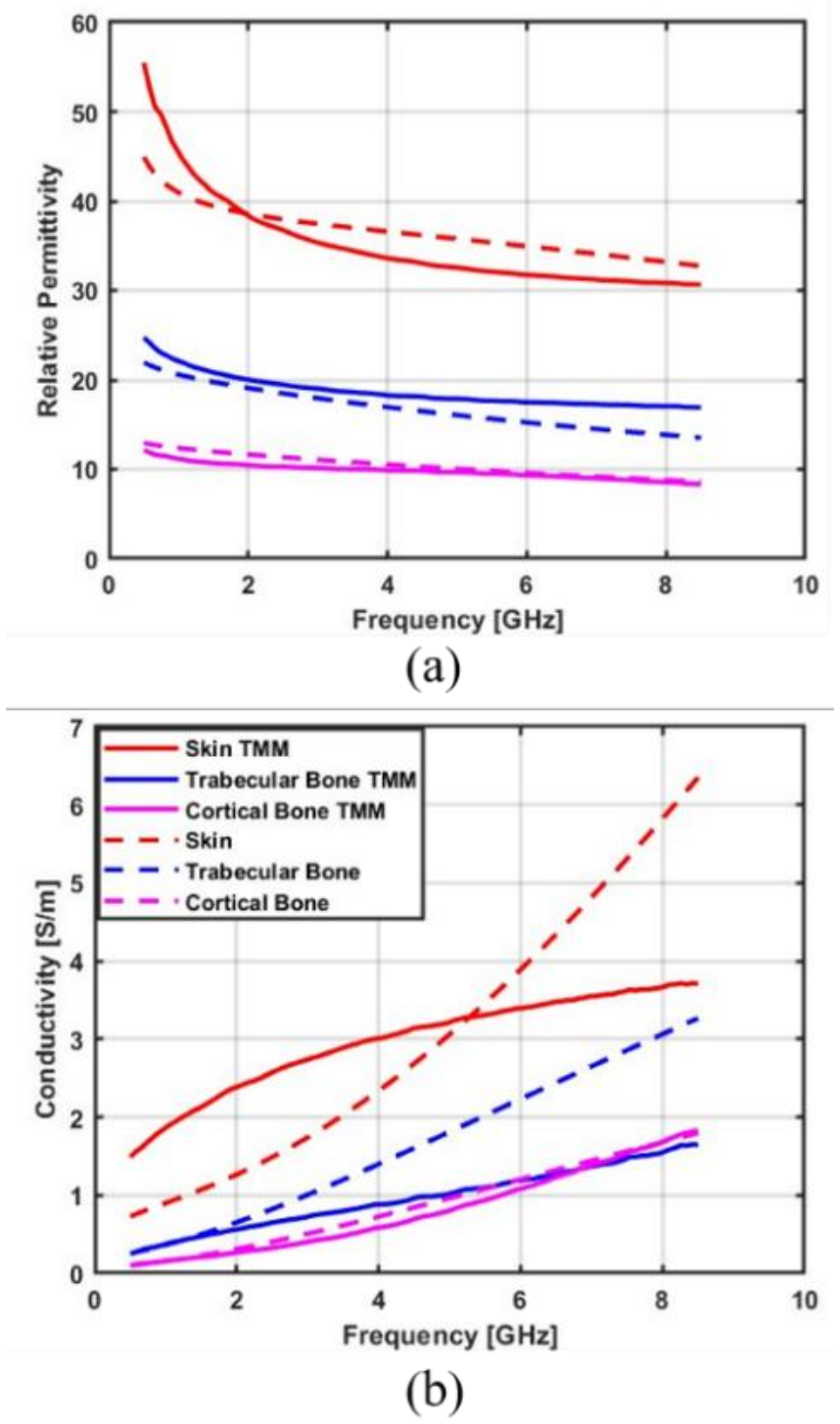

**FIGURE 5. Dielectric properties of the solid TMMs (solid lines) and the corresponding biological tissues (dashed lines) over the 0.5–8.5 GHz frequency band, from [23]: (a) relative permittivity and (b) conductivity.**

TABLE IV
DIELECTRIC PROPERTIES OF THE TMMS AND THE CORRESPONDING BIOLOGICAL TISSUES AT 3 GHZ

| Target tissue | | Dielectric properties @ 3 GHz | |
| --- | --- | --- | --- |
| | | $\boldsymbol{\varepsilon}'$ | $\boldsymbol{\sigma}$ **(S/m)** |
| CB | TMM | 9.81 | 0.86 |
| | Tissue | 11.06 | 0.50 |
| | Average percentage difference (%) | 11 | 41 |
| Healthy TB | TMM | 18.84 | 1.48 |
| | Tissue | 17.94 | 1.00 |
| | Average percentage difference (%) | 4.7 | 48 |
| OP TB | TMM | 16.57 | 1.27 |
| | Tissue | 17.18 | 2.83 |
| | Average percentage difference (%) | 3.5 | 55 |
| OA TB | TMM | 28.95 | 2.14 |
| | Tissue | 26.37 | 4.35 |
| | Average percentage difference (%) | 9.7 | 50 |
| Skin | TMM | 38.33 | 2.57 |
| | Tissue | 37.45 | 1.74 |
| | Average percentage difference (%) | 2.3 | 47 |

CB = cortical bone, TB = trabecular bone, OP = osteoporotic, OA = osteoarthritic.

TABLE V
DIELECTRIC PROPERTIES OF THE SOLID TMMS FROM [23] AND THE CORRESPONDING BIOLOGICAL TISSUES AT 3 GHZ

| Target tissue | Average percentage difference | |
| --- | --- | --- |
| | $\boldsymbol{\varepsilon}'$ **(%)** | $\boldsymbol{\sigma}$ **(S/m) (%)** |
| CB | 3.93 | 0.64 |
| TB | 6.13 | 9.21 |
| Skin | 10.66 | 41.82 |

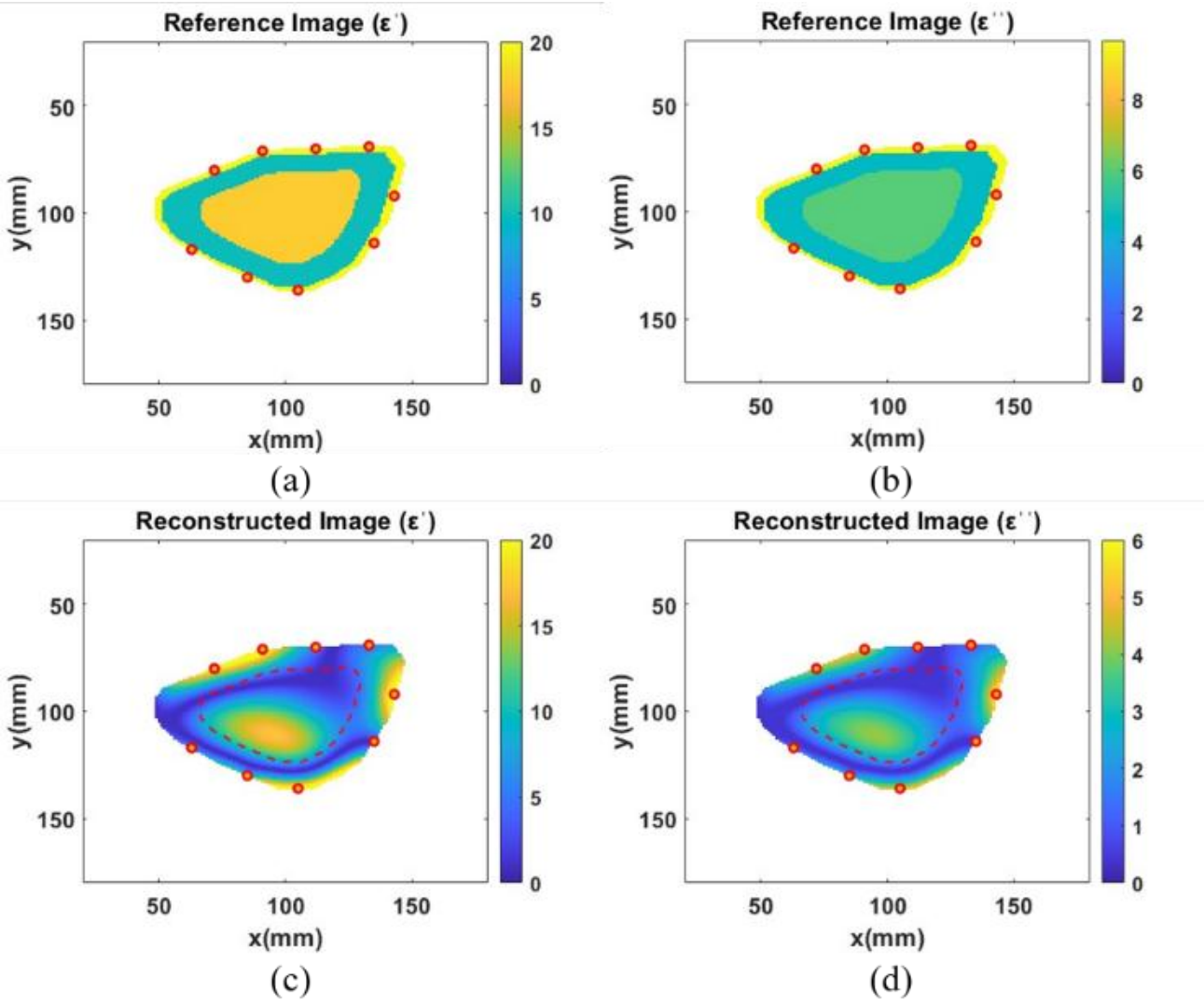

**FIGURE 6. 2D reference (a), (b) and reconstructed (c), (d) distributions of the real (left) and imaginary (right) parts of complex permittivity at 3.35 GHz of P1. The red dotted line represents the reference target profiles, while the orange circles stand for the antennas.**

As already mentioned, also a measurement for each empty mold was conducted, which was used to calibrate the experimental data. The implemented FDTD simulations, described in Section II.F, were used as a forward solver during the inversion process, as already done previously [48]-[49]. This procedure was performed in a uniform grid cell size of 1 mm.

A parametric analysis was performed to properly set the values of the different parameters of the algorithms. The reconstruction frequency of phantoms P1 and P2 was set at 3.35 GHz, whereas the properties of P3 were reconstructed at 3.41 GHz since the results were found to carry more information at this frequency value. The reason for this choice refers to the fact that the main principle of MWI relies on the dielectric contrast between the different investigated materials. Several tests on the optimization of the reconstruction frequency have been conducted, leading to the conclusion that the nature of the trabecular phantoms (i.e., healthy, osteoporotic and osteoarthritic) and its contrast against the cortical one determined a difference in the selection of the proper frequency. Particularly, the contrast between the osteoarthritic trabecular bone and the healthy cortical one is higher, resulting in the optimized choice of 3.41 GHz for the reconstruction. Instead, 3.35 GHz was set as the reconstruction frequency for the healthy and osteoporotic cases, where the contrast against the cortical tissue is similar. This allowed us to achieve more significant results in terms of reconstructed properties. The main aim of the study was to determine whether it was possible to distinguish between the different analyzed cases based on the reconstructed properties. The study demonstrated that the employed materials and the selected frequencies of reconstructions made it feasible to discriminate the conditions (i.e., healthy, osteoporotic, osteoarthritic bone) of the trabecular bone region based on the retrieved properties. The 2D reconstructed real and imaginary parts of complex permittivity profiles for each phantom using mold A (i.e., P1, P2 and P3) are reported in Figure 6, Figure 7 and Figure 8, respectively.

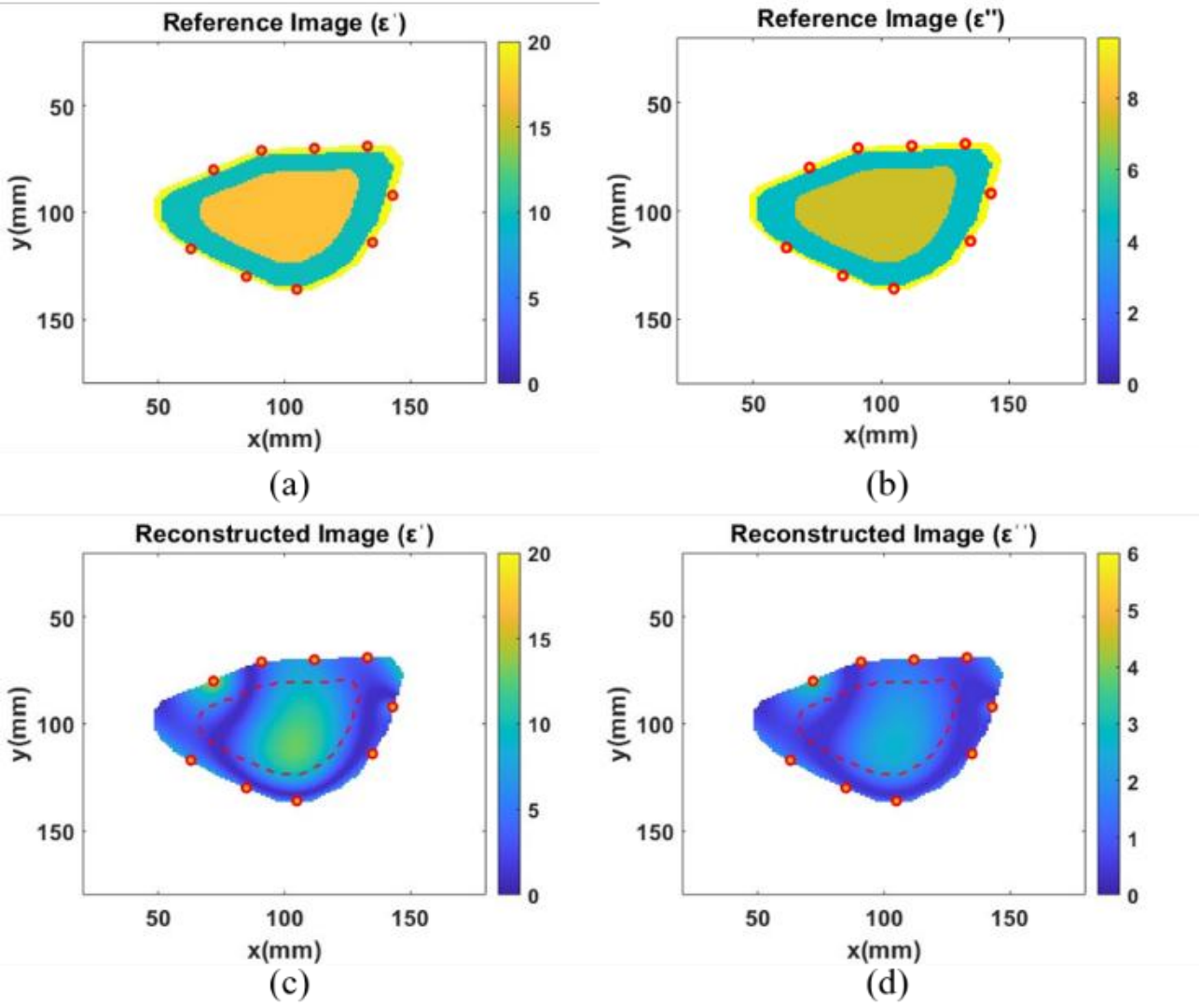

**FIGURE 7. 2D reference (a), (b) and reconstructed (c), (d) distributions of the real (left) and imaginary (right) parts of complex permittivity at 3.35 GHz of P2. The red dotted line represents the reference target profiles, while the orange circles stand for the antennas.**

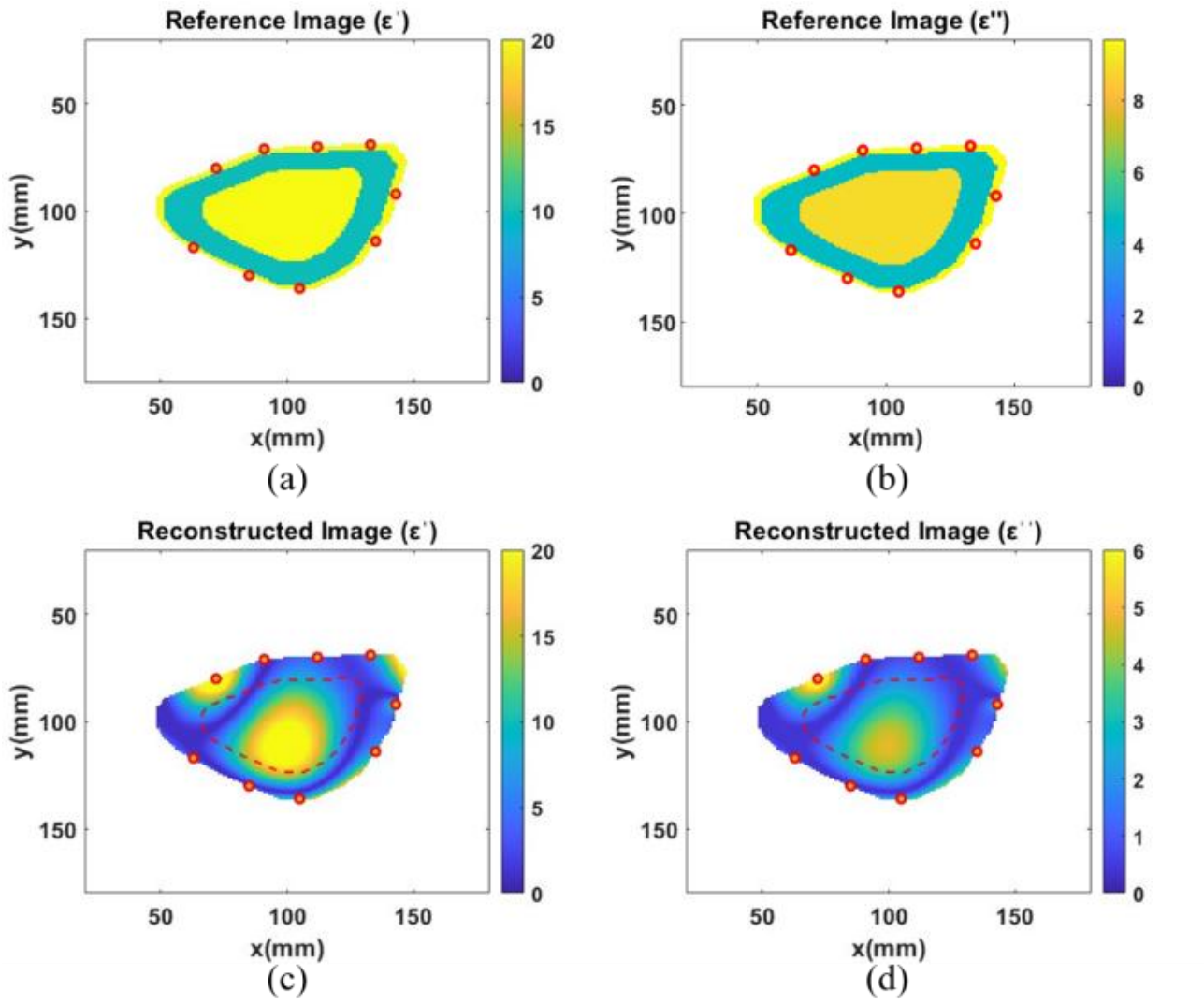

**FIGURE 8. 2D reference (a), (b) and reconstructed (c), (d) distributions of the real (left) and imaginary (right) parts of complex permittivity at 3.41 GHz of P3. The red dotted line represents the reference target profiles, while the orange circles stand for the antennas.**

As can be noticed from these qualitative reconstructions, the method performed well in reconstructing all the phantoms, even when the osteoarthritic trabecular bone TMM, which has higher dielectric properties than the surrounding layers, is involved (i.e., P3). Apparently, within the reconstructions referred to the cases involving the osteoporotic trabecular TMM (i.e., P2), the shape and location of the target trabecular region are less accurate than in the other cases. The osteoporotic tissue is the one characterized by the lowest dielectric properties. This could have affected the reconstructions, suggesting that the proposed method performs better in contexts with higher contrast between adjacent layers.

It was observed that when employing phantoms including the osteoarthritic trabecular bone TMMs (i.e., P3), higher values of the threshold were required to achieve better performance. This may probably be related to the higher dielectric properties of the osteoarthritic trabecular bone compared to the other tissues involved in the measurements.

Moreover, in every reconstruction, the skin layer has not been recovered, as previously observed in numerical and experimental scenarios involving simpler phantoms [31]-[32]. However, that was expected as documented in other works concerning MWT when skin is implied [36].

### *C. 2D IMAGE RECONSTRUCTIONS OF MOLD B (CARBON BLACK-BASED) EXPERIMENTAL PHANTOMS*

The liquid TMMs representing the human fat and the different kinds of trabecular bone have been arranged within the four-layered carbon black structure for the imaging acquisition of mold B phantoms. The skin-like layer and the cortical bone-like one, in this case, are represented by solid carbon black phantoms with compatible human tissues’ properties, as shown before. Following what is mentioned in Section III.B, the acquisitions of phantom P4 and P5 (i.e., normal and osteoporotic trabecular TMM) have been performed at 3.35 GHz while the measurements regarding P6, involving the osteoarthritic trabecular TMM, have been performed at 3.41 GHz. The reconstructed dielectric properties of the phantoms using mold B are reported in Figure 9, Figure 10 and Figure 11. Almost the same considerations, as in Section III.B regarding mold A phantoms, can be done for mold B phantoms.

In particular, both the real and the imaginary part of the complex permittivity of phantom P6 report a very high contrast between the reconstructed trabecular bone properties and the surrounding tissues.

Even in this case, the skin is never reconstructed, and the strongest antenna reflections can be seen within the reconstruction of P6.

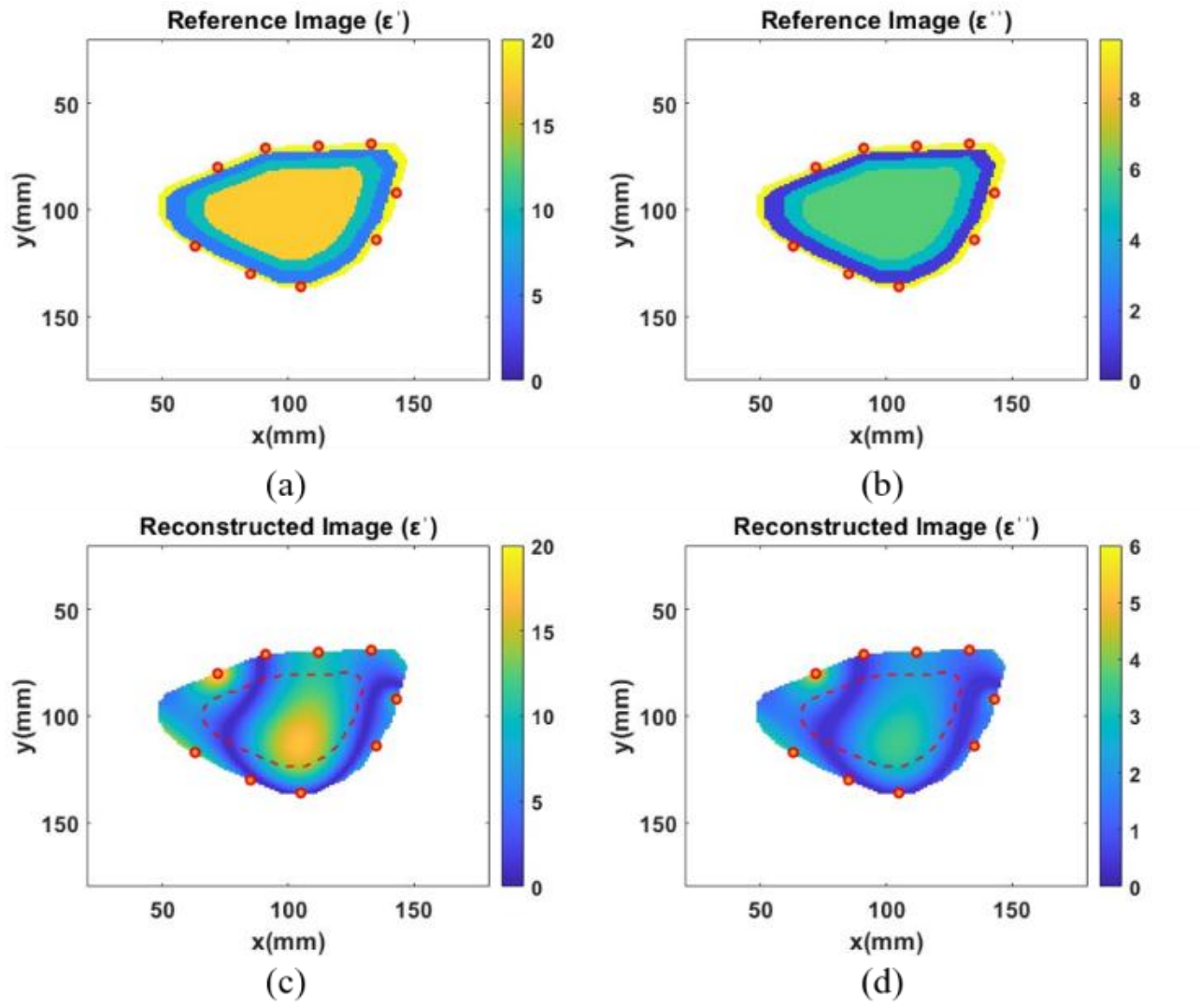

**FIGURE 9. 2D reference (a), (b) and reconstructed (c), (d) distributions of the real (left) and imaginary (right) parts of complex permittivity at 3.35 GHz of P4. The red dotted line represents the reference target profiles, while the orange circles stand for the antennas.**

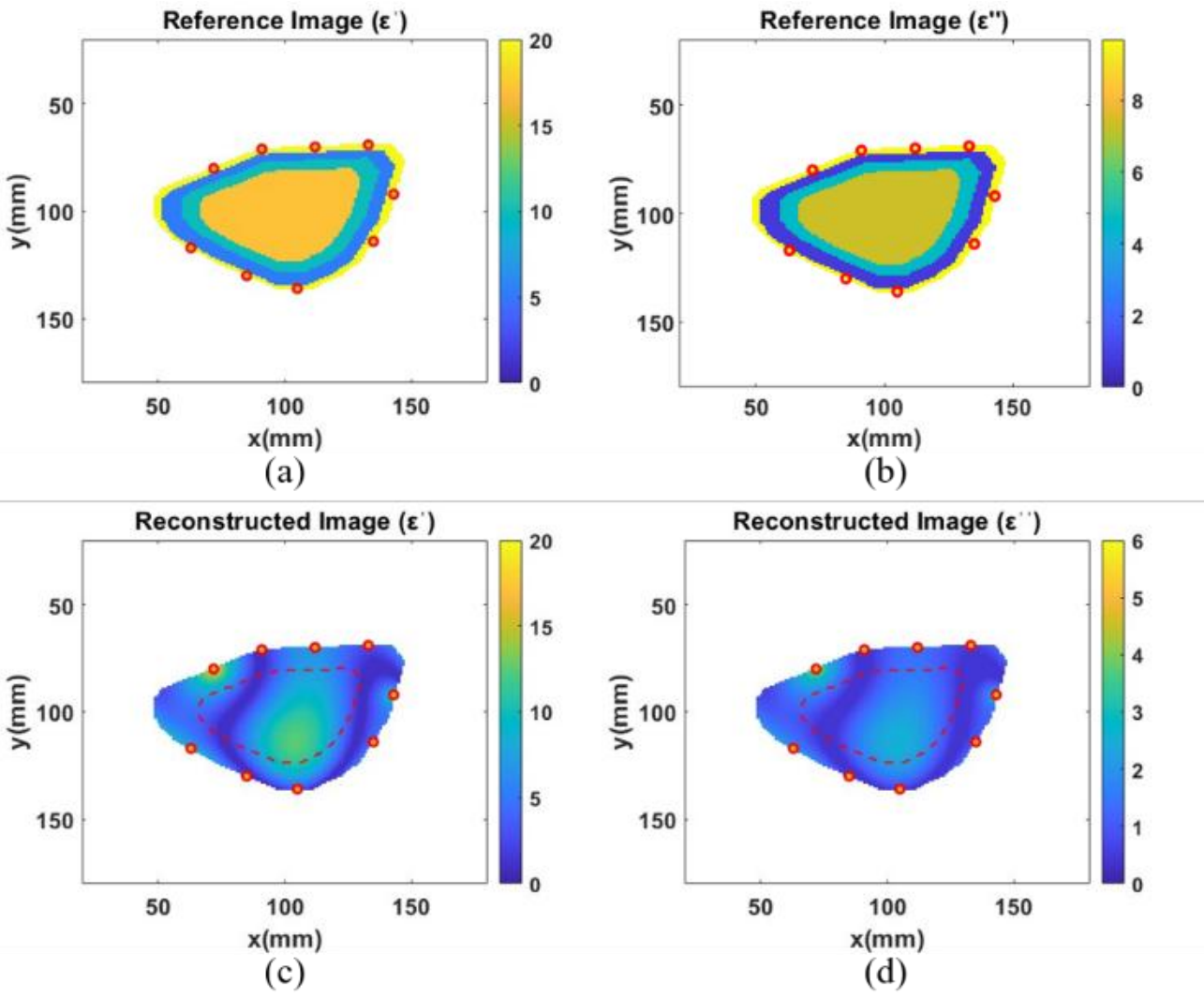

**FIGURE 10. 2D reference (a), (b) and reconstructed (c), (d) distributions of the real (left) and imaginary (right) parts of complex permittivity at 3.35 GHz of P5. The red dotted line represents the reference target profiles, while the orange circles stand for the antennas.**

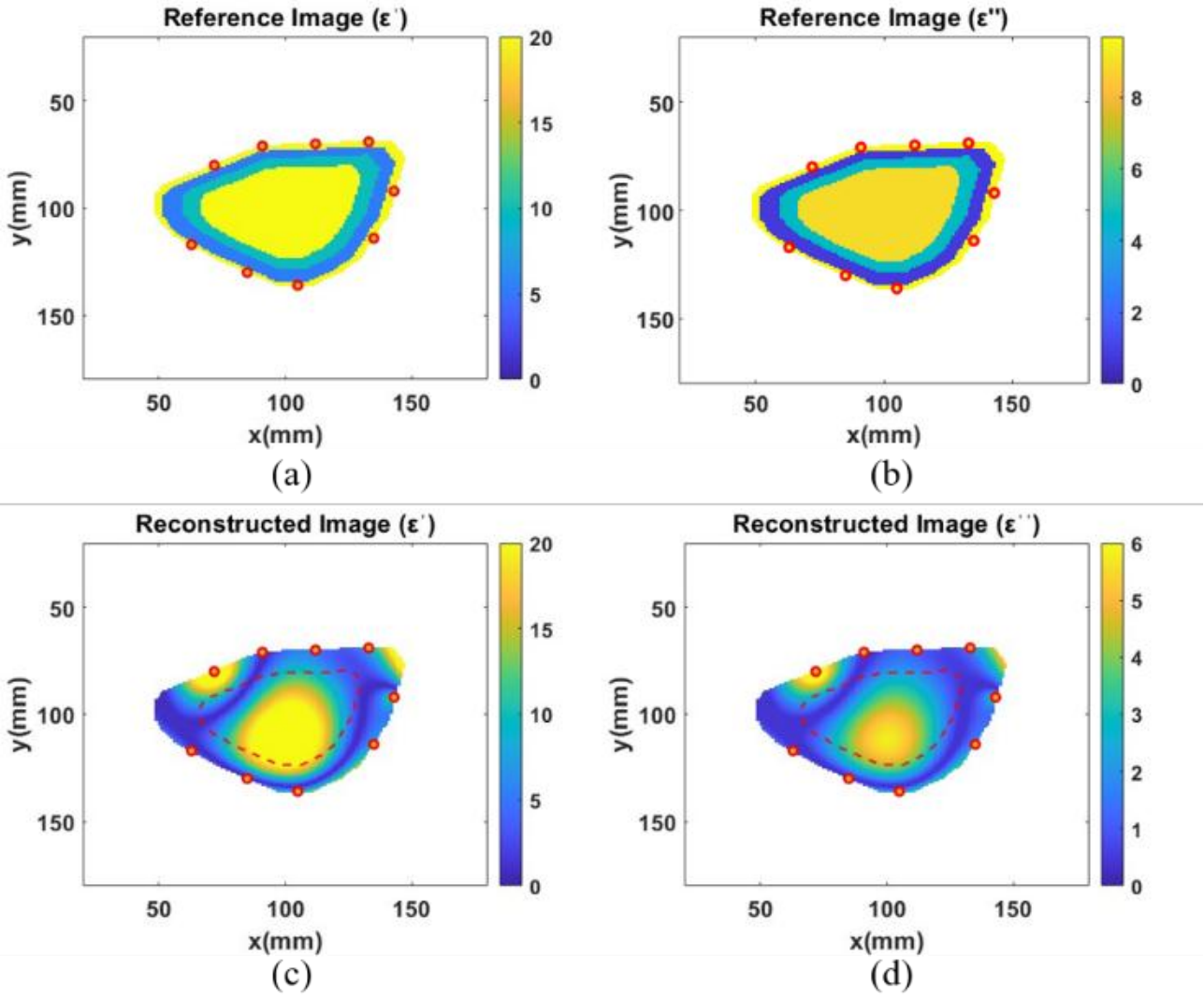

**FIGURE 11. 2D reference (a), (b) and reconstructed (c), (d) distributions of the real (left) and imaginary (right) parts of complex permittivity at 3.41 GHz of P6. The red dotted line represents the reference target profiles, while the orange circles stand for the antennas.**

## *D. INVESTIGATION OF THE ROBUSTNESS OF THE METHOD*

The employed imaging algorithm has been evaluated even in terms of robustness. This specific investigation has been carried out to analyze the results in terms of a punctual “metric”, which is able to provide and insight on the performance of the employed imaging method from a worst-case point of view. Conversely, the NRMSE and SSIM metrics focus on the overall performance of the reconstruction algorithm. In particular, for each case, a comparison between the peak value of the real and the imaginary parts of the complex permittivity of the reference and reconstructed bone phantoms has been investigated. In Figures 12 and 13 the results of this analysis are displayed. As can be noticed, the peak values of the reconstructed properties related to mold A are slightly higher than the ones related to mold B, except for what concerns the reconstructions of the osteoarthritic phantoms P3 and P6 (i.e., the third column of the bar plots).

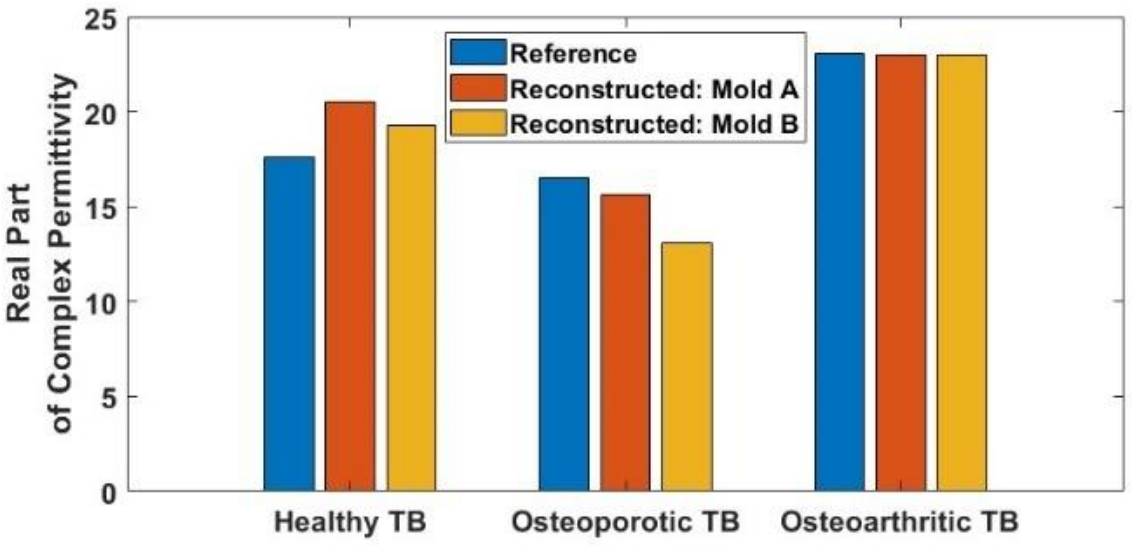

**FIGURE 12. Peak values of the real part of complex permittivity of reference and reconstructed bone phantoms across the two different molds.**

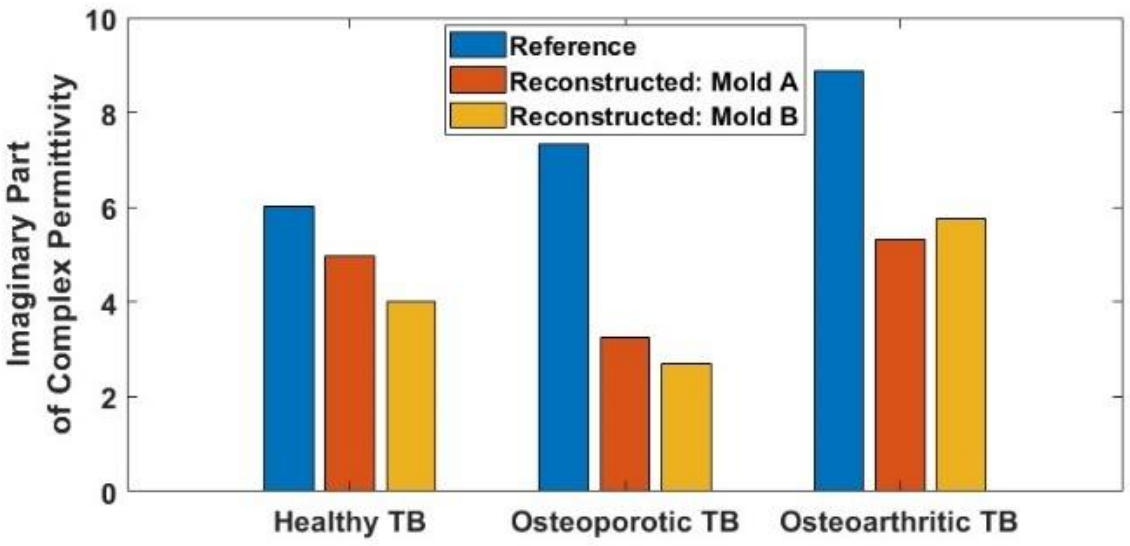

**FIGURE 13. Peak values of the imaginary part of complex permittivity of reference and reconstructed bone phantoms across the two different molds.**

Moreover, for what concerns the reconstructed imaginary part of all the phantoms, Figure 13 shows that the reference value is never reached, regardless of the mold type involved.

However, based on the calculated peak values, the healthy and the diseased scenarios can be distinguished based on the reconstructed properties at the chosen reconstruction frequency.

## *E. NRMSE AND SSIM OF THE RECONSTRUCTED PROPERTIES*

The NRMSE and the SSIM have been calculated to quantitatively evaluate the performance of the proposed imaging algorithm. The results of the two metrics for both $\varepsilon'$ and $\varepsilon''$ are reported in Table V. The table shows overall good values for each experiment. Indeed, as can be seen also in Figures 6 - 11, the method succeeded in detecting and positioning the target region (i.e., the trabecular bone region) and reliable recovery of the properties can be noticed.

The achieved NRMSE values, which suggest a relatively high error computed by comparing the reference and the reconstructed models, could be due to the measurements carried out in a noisy environment, where it is difficult to predict the level of signal-to-noise ratio (SNR). Moreover, as previously mentioned, this metric has been calculated considering the entire reference and reconstructed images, which may have influenced the obtained performance.

TABLE V
NRMSE AND SSIM BETWEEN THE REFERENCE AND RECONSTRUCTED BONE PHANTOM DIELECTRIC PROPERTIES. P1, P2, AND P3 REPRESENT RESPECTIVELY THE NORMAL, OSTEOPOROTIC AND OSTEOARTHRITIC BONE IN MOLD A; P4, P5, AND P6 REPRESENT RESPECTIVELY THE NORMAL, OSTEOPOROTIC AND OSTEOARTHRITIC BONE IN MOLD B.

| Phantoms | | NRMSE | SSIM |
| --- | --- | --- | --- |
| P1 | $\varepsilon'$ | 0.591 | 0.955 |
| | $\varepsilon''$ | 0.774 | 0.840 |
| P2 | $\varepsilon'$ | 0.727 | 0.958 |
| | $\varepsilon''$ | 0.963 | 0.825 |
| P3 | $\varepsilon'$ | 0.806 | 0.958 |
| | $\varepsilon''$ | 0.961 | 0.825 |
| P4 | $\varepsilon'$ | 0.722 | 0.966 |
| | $\varepsilon''$ | 0.927 | 0.840 |
| P5 | $\varepsilon'$ | 0.716 | 0.952 |
| | $\varepsilon''$ | 0.945 | 0.821 |
| P6 | $\varepsilon'$ | 0.804 | 0.946 |
| | $\varepsilon''$ | 0.966 | 0.825 |

In [22], a similar investigation as in this study has been conducted, employing a simpler phantom (i.e., a circular two-layer phantom) reconstructed through the same DBIM/$L_2$-IMATCS imaging algorithm. The resulting NRMSE, in the present study, as expected, is higher due to the more geometrically complex scenario involving more layers. The performance in terms of SSIM, which was calculated among pixels within the target region only, revealed good values suggesting that promising reconstruction in terms of similarity with the reference complex dielectric profiles can be achieved.

## IV. CONCLUSION

This study explores the MWT reconstruction of different experimental bone phantoms considering both healthy and diseased scenarios. Five liquid TMMs including phantoms mimicking both healthy and diseased trabecular tissues of the human bones have been realized and dielectrically characterized. The dielectric properties of the developed TMMs were found to be compliant with the reference dielectric properties of corresponding human tissues in the investigated frequency range.

Two different 3D models have been considered to perform imaging investigations, representing healthy, osteoporotic and osteoarthritic scenarios. The 2D reconstructed images showing the complex dielectric profiles of the phantoms exhibited good reconstructions in terms of position and properties of the retrieved target trabecular bone region. The reconstructions of the osteoporotic scenarios were the most challenging, probably due to the low dielectric properties of the osteoporotic trabecular bone TMM compared to the surrounding TMMs.

No significant differences have been observed between the reconstructions across the two different molds, suggesting the possibility of using indistinctly liquid and solid phantoms for this kind of application.

The results of the study proved the validity of the proposed imaging method involving the designed phantoms in reconstructing the desired scenarios, in both healthy and diseased cases. The normal, osteoporotic and osteoarthritic trabecular bones can be distinguished based on the retrieved properties in an experimental context with an average percentage difference of 25%.

Future works may focus towards the realization of more complex and realistic phantoms reproducing as accurately as possible the anatomic structure of the human bones. Moreover, it may be worth exploring higher frequencies applications, around 8-9 GHz, as previously investigated in [54]-[55], in such a way to obtain improved resolution images of the bone inner structures.

## ACKNOWLEDGMENT

The research leading to these results has received funding from the Erasmus+ Traineeship Programme. Moreover, this work has been partially supported by the European Union-Next Generation EU within the Italian Ministry of University and Research PRIN 2022 program, grant no. 2022HXKNAT.

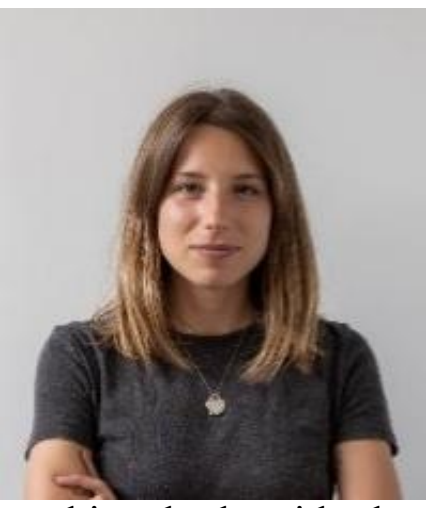

**Alessia Cannatà** (M’21) became a Member of IEEE in 2021. She was born in 1996 in Milan, Italy. She received her B. S. degree in Bioengineering in 2019 and her M. Sc. degree in Bioengineering (*cum laude*) in 2021, both at the University of Pavia, Pavia, Italy. She graduated with a thesis concerning the dielectric and mechanical characterization of bi-modal tissue-mimicking phantoms. She is currently a PhD student at the University of Pavia, Pavia, Italy, working both with the Microwave Laboratory and the Bioengineering Laboratory in the Department of Electrical, Computer and Biomedical Engineering. During 2023, she spent five months in Galway, Ireland, working at the Translational Medical Device Lab in the University of Galway thanks to an Erasmus+ Traineeship Programme. Her current research interests include microwave imaging, multi-modal characterization and imaging algorithms.

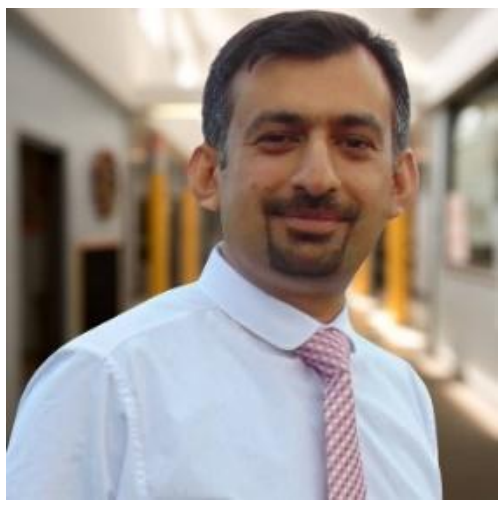

**Adnan Elahi** received a B.S. degree in computer engineering from COMSATS University, Pakistan, an M.Sc. degree in embedded digital systems from the University of Sussex, U.K., and an M.Sc. degree in data analytics and a PhD degree in electronic engineering from the University of Galway. His PhD research focused on investigating and developing novel signal-processing algorithms to improve microwave imaging of the breast. He is currently a Lecturer in medical electronics and the Co-Director of the Translational Medical Device Laboratory at the University of Galway. His current research spans the disciplines of engineering and medicine, with a particular focus on smart devices for remote patient monitoring, novel and personalized therapeutics using RF/microwave and pulsed-field ablation, and AI/machine learning for biomedical signals.

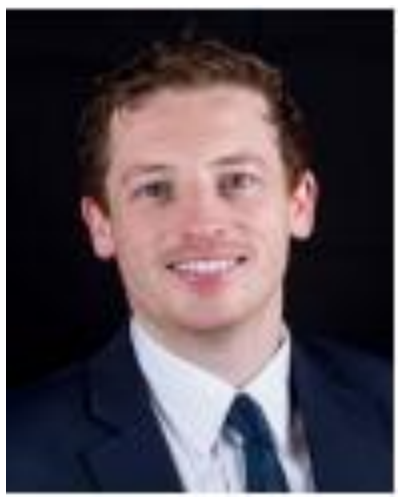

**Martin O’Halloran** received a BE degree in Electronic and Computer Engineering from the University of Galway in 2004 and a PhD in Electrical Engineering from the University of Galway in 2009. He is currently a full Professor of Medical Electronics at the University of Galway, with a research focus on applied medical device development. In parallel, he leads Ireland’s BioInnovate program, a sister program of Stanford’s BioDesign. Finally, he is a seven-time recipient of funding from the European Research Council (ERC).

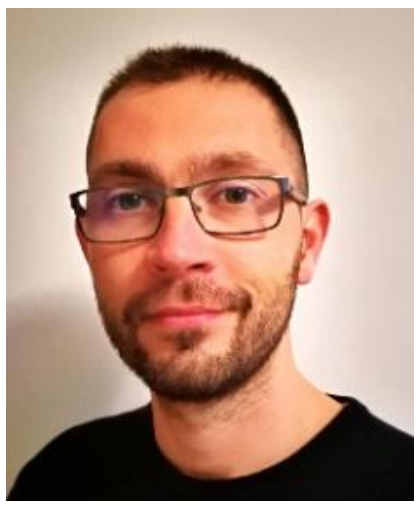

**Marco Pasian** (Senior Member, IEEE) was born in 1980. He received the M.Sc. degree (cum laude) in electronic engineering and the Ph.D. degree in electronics and computer science from the University of Pavia, Pavia, Italy, in 2005 and 2009, respectively.

From 2004 to 2008, he spent periods at the European Space Agency, Darmstadt, Germany, the Carlo Gavazzi Space, Milan, Italy, and the TNO, Defense, Security and Safety, The Hague, The Netherlands. From 2009 to 2013, he was a Post-Doctoral Researcher with the Microwave Laboratory, University of Pavia, where he was an Assistant Professor from 2013 to 2020 and has been an Associate Professor since 2020. He has been Principal Investigator, or Unit Coordinator, for several competitive European and Italian grants. In addition, he has also been Project Manager, Scientific Manager, or Consultant for several projects in collaborations with European and Italian research centers and industries, including the European Space Agency. His research interests include microwave and millimeter wave components, systems, and technologies, including substrate integrated waveguides, for space applications and investigation of complex, nonstandard media, most notably for biomedical imaging and cryosphere monitoring.

Prof. Pasian is a member of the European Microwave Association (EuMA) and the Italian Society on Electromagnetism (SIEm). He was the Technical Program Committee (TPC) Chair at the European Microwave Conference 2022, and served as TPC Co-Chair, TPC member, Conference Prize Committee Chair, and Finance Chair for other IEEE and EuMA Conferences. He is an Associate Editor of the IEEE JOURNAL OF ELECTROMAGNETICS, RF AND MICROWAVES IN MEDICINE AND BIOLOGY and the Editor-in-Chief of the *EuMA International Journal of Microwave and Wireless Technologies*.

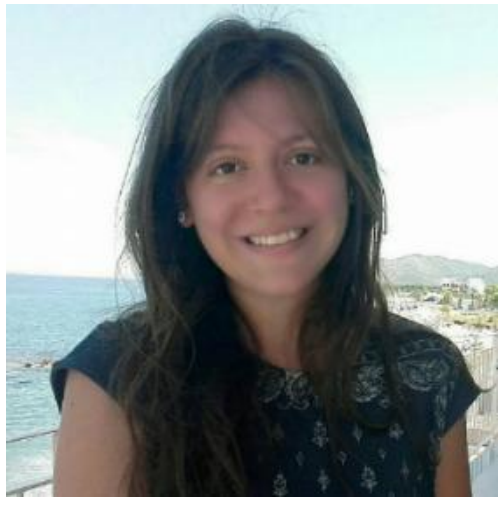

**Simona Di Meo** (Member, IEEE) was born in 1992. She received the M.Sc. degree (*cum laude*) in electronic engineering and the Ph.D. degree in electronics and computer science from the University of Pavia, Pavia, Italy, in 2016 and 2020, respectively. She is currently an Assistant Professor with both the Microwave Laboratory and the Bioengineering Laboratory of the University of Pavia. Her current research interests include innovative techniques for early breast cancer detection. She was the Co-Principal Investigator (Co-PI) with the University of Pavia funding BlueSky Research Project MULTIWAVE.

She was the Education and research cooperation committee Chair and member of the Technical Program Committee for the Mediterranean Microwave Symposium 2022, and Student Activity Chair for the European Microwave Week 2022.

She is a member of the IEEE AP-S, MTT-S, EMB-S, WiE, the Italian Society on Electromagnetism (SIEm), and member of the National Group of Bioengineering (GNB). She was the recipient of several awards and recognitions, including the IEEE AP-S Eugene F. Knott Memorial Pre-Doctoral Research Award in 2015, the IEEE AP-S Doctoral Research Grant in 2018, the IEEE AP-S Fellowship in 2022, and several Young Scientist Awards in the framework of URSI conferences.

Dr. Di Meo is Associate Editor of the *IET Healthcare Technology Letters* and Editorial Board member of the *IEEE Open Journal of Engineering in Medicine and Biology*.

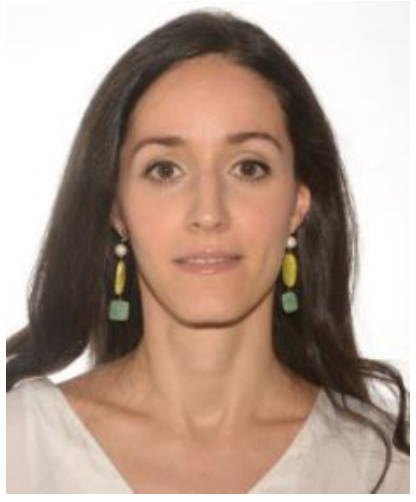

**Giulia Matrone** (Member, IEEE) was born in Pavia, Italy, in 1985. She received the B.Sc. and M.Sc. degrees (both cum laude) in Biomedical Engineering, and the Ph.D. degree in Bioengineering and Bioinformatics from the University of Pavia, in 2006, 2008 and 2012, respectively. She is currently an Associate Professor of Bioengineering with the Department of Electrical, Computer and Biomedical Engineering, University of Pavia, Pavia, Italy, where she leads research activities on diagnostic ultrasound and microwave image formation techniques within the Bioengineering Lab. group. Her research interests include ultrasound medical imaging, beamforming methods, ultrasound simulation, micro/millimeter-wave imaging for biomedical applications, biomedical signal and image processing. Prof. Matrone is member of the IEEE EMB and IEEE UFFC Societies, and of the Italian National Group of Bioengineering (GNB). She was an Associate Editor of the IEEE ACCESS (2019-2022), and she has been member of the IEEE International Ultrasonics Symposium Technical Program Committee since 2020.

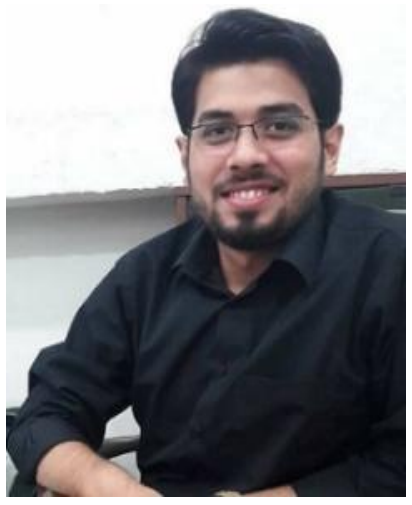

**Bilal Amin** is a Postdoctoral Researcher at the School of Medicine, University of Galway, Ireland. He received his PhD in Electrical and Electronics Engineering from the University of Galway, Ireland. He did his BS in 2013, securing First Class, in Electrical Engineering from COMSATS University Lahore, Pakistan under the auspices of the National ICT scholarship program. In 2015, he earned his master’s degree with distinction, in Electrical Engineering from COMSATS University Islamabad, Pakistan. Dr Bilal’s main research interest is bioelectromagnetics in Healthcare, with particular attention to microwave bone imaging, dielectric characterisation of biological tissues, cardiac implant antenna design, microwave ablation antenna design, and medical signal processing with an academic background in clinical and biomedical engineering. He has received over 12 national and international awards and is a member of COST (European Cooperation in Science and Technology) Action MiMED and COST Action EMF-MED.